# GNSS Interference Source Localization by Dual-attribute Scoring method with ADS-B Crowdsourcing Data

Xiang Tian[1], Zhipeng Wang[2], Xin Chen[1,*]

[1] School of Automation and Intelligent Sensing, Shanghai Jiao Tong University, Shanghai 200240, China

[2] School of Electronic Information Engineering, Beihang University, Beijing 100191, China

Corresponding author: Xin Chen (xin.chen@sjtu.edu.cn)

## Abstract

Global navigation satellite system (GNSS) interference can cause navigation-quality degradation, reporting interruptions, or kinematic inconsistencies in Automatic Dependent Surveillance–Broadcast (ADS-B) data. Although anomaly-detection labels provide spatial evidence for localization, false positives, missed detections, and nonuniform flight-route sampling degrade position estimation. To address these factors, an event-adaptive label-field log-score localization (LFL) method is proposed to estimate the GNSS interference source position by utilizing both normal and anomalous ADS-B observations. For each candidate source location, LFL calibrates a distance-dependent logistic response according to the event’s normal and anomalous ADS-B observations. Candidate scores combine anomalous-observation support with penalties for assigning high anomaly probabilities to normal observations. LFL is evaluated using two retrospective events with three label fields each, together with controlled semi-synthetic experiments that preserve measured flight trajectories. Across the six event–screening combinations, the median geodesic distance to the reference source locations is 12.3 km for LFL, compared with 17.4 km for the line-of-sight-only baseline. Across six controlled settings, incorporating the normal-observation score reduces median localization error relative to scoring anomalous observations alone. High missed-detection rates, sparse source-related anomalies, and strongly directional effects increase localization error. These results support localization from imperfect ADS-B labels when both classes retain informative spatial contrast compatible with the radial response.

**Keywords:** ADS-B; GNSS interference; source localization; label uncertainty; spatial scan statistic

# I. Introduction

Global navigation satellite systems (GNSS) provide positioning, navigation, and timing services that support aviation surveillance, air traffic management, and flight operations (Morales-Ferre et al. 2020). Because received GNSS signals have low power and civil signal structures are publicly known, airborne receivers are vulnerable to jamming, spoofing, and unintentional radio-frequency interference (Borio et al. 2016; Psiaki and Humphreys 2016; Yizengaw 2024). Such interference can degrade signal reception (Sophan et al. 2024; Osechas et al. 2022), introduce aircraft position errors (Hussong et al. 2025), and affect the quality of GNSS-dependent surveillance data (Pleninger et al. 2025b). Timely interference detection and source localization therefore support operational response, incident investigation, and mitigation (Dempster and Cetin 2016).

Jamming detection commonly relies on received-power variations, spectral features, and tracking degradation (Balaei and Dempster 2009; Axell et al. 2015), whereas spoofing detection also examines correlation distortions, signal arrival directions, and cross-consistency among navigation measurements (Psiaki and Humphreys 2016). These indicators are analyzed using statistical tests and learning-based methods, while visual–inertial observations (Gu et al. 2021) and terrestrial radio measurements (Oligeri et al. 2022; Foruhandeh et al. 2024) provide independent references for verifying GNSS-derived positions. Beyond detection, source localization estimates transmitter coordinates using angle of arrival (Lehmann et al. 2026), received signal strength (Wang and Morton 2020), time differences of arrival (Cetin et al. 2014; Gattis et al. 2026), or combined time and frequency differences of arrival (Ho and Xu 2004). Although low-cost ground sensors (Dimc et al. 2017) and airborne GNSS receivers (Spanghero et al. 2025) offer flexible deployment options, sustaining wide-area coverage still depends on sensor infrastructure and platform availability.

In addition to geographically distributed GNSS receiver networks (Kim et al. 2020), operational data streams provide complementary spatial evidence for interference detection and source localization. Prior studies have utilized Automatic Dependent Surveillance–Broadcast (ADS-B) data (Liu et al. 2025b), Automatic Identification System (AIS) reports (Zhou et al. 2026), and smartphone measurements (Spens et al. 2022; Olsson et al. 2026). Whereas AIS observations mainly cover sea routes, inland waterways, and ports, and smartphone crowdsourcing depends on user participation and data-sharing consent, aircraft routinely traverse wide areas and broadcast standardized ADS-B messages along their routes. Existing ADS-B receiver networks collect these broadcasts across multiple flights, enabling joint interference detection and localization with spatial coverage governed by flight trajectories and reception conditions.

ADS-B is a cooperative surveillance technology through which aircraft periodically broadcast their position, altitude, velocity, identification, and available navigation-quality information to ground stations and suitably equipped aircraft (Strohmeier et al. 2015; Sun et al. 2020). Reported horizontal position and velocity are primarily obtained from GNSS-based onboard navigation solutions. Navigation Integrity Category (NIC), Navigation Accuracy Category for Position (NACp), Source Integrity Level (SIL), and Geometric Vertical Accuracy (GVA) describe different aspects of the reported navigation integrity and accuracy (Federal Aviation Administration 2015). Together with reporting continuity and kinematic consistency, these indicators support the assessment of navigation performance along flight trajectories (Ali et al. 2015; Ali et al. 2017).

GNSS interference can reduce reported navigation quality (Liu et al. 2020; Pleninger et al. 2025a), interrupt position reporting, or cause inconsistencies in reported aircraft motion (Pleninger et al. 2025b; Zuo et al. 2023). When these changes occur across multiple aircraft within a common time interval and region, their spatiotemporal association provides evidence for identifying an interference event (Liu et al. 2025b). In crowd-sensor networks, reception timing can also be used to check reported trajectories (Leonardi and Sirbu 2021).

Existing ADS-B-based localization methods derive constraints on the interference-transmitter location from trajectory geometry, propagation and receiver-response models, or learned relationships among aircraft observations. Reporting-gap methods use the locations where position reporting stops and resumes to narrow the search area for the transmitter (Jonas and Vitan 2019). Convex cone fitting uses the positions and altitudes of observations with low NIC values to approximate the affected airspace and takes the fitted apex as the source estimate (Dacus et al. 2023). Propagation-based methods relate aircraft observations to candidate transmitter locations using radio-horizon constraints (Schäfer et al. 2023), free-space propagation, and empirical relationships between NIC and received interference power (Liu et al. 2022). A nonlinear least-squares formulation combines a calibrated quality-to-power relationship with a propagation model to jointly estimate source position and effective transmit power (Liu et al. 2025a).

Learning-based methods infer source position from patterns in multiple aircraft trajectories. Cai et al. (2024) use convolutional layers to extract features from individual trajectory segments and an attention mechanism to aggregate information across aircraft. The network predicts discrete classes representing relative source positions. These predictions are mapped to geographic coordinates and combined to obtain the source estimate. At the system level, a near-real-time monitoring pipeline combines flight-level screening and event clustering with localization based on line of sight (LOS) (Liu et al. 2025b).

Each approach has specific dependencies: reporting-gap methods rely on identifiable reporting interruptions, geometric fitting requires adequate sampling of the affected airspace, propagation-based estimates can be biased when assumed propagation or receiver responses mismatch the event, and learning-based methods depend on how well training data represent unseen events. Within an identified interference event, however, each ADS-B observation with a usable position can be labeled as normal or anomalous using available navigation-quality and trajectory evidence. The reported positions of both classes reveal where anomalous labels are more or less prevalent among available observations, providing spatial contrast informative of the transmitter location.

Two factors complicate the interpretation of this spatial evidence. First, equipment faults, reception gaps, and track-processing errors can mimic the effects of interference (Syd Ali et al. 2014; Ali et al. 2017), causing unaffected observations to be labeled anomalous. Conversely, affected observations may remain labeled normal if they do not meet the screening criteria. Second, flight routes sample the region unevenly. A densely sampled route may contain many anomalous observations even when the fraction labeled anomalous is small. Limited directional coverage can also leave the transmitter location weakly constrained (Bishop et al. 2010).

We propose event-adaptive label-field log-score localization (LFL) to rank candidate transmitter locations using both normal and anomalous ADS-B observations. For each candidate, LFL estimates anomaly proportions within successive distance intervals to relate anomaly counts to the number of available observations. A continuous response is then calibrated from the radial profile derived from the current event’s labels. The response describes how the probability of an anomalous label decreases with distance. Higher predicted anomaly probabilities yield higher scores for anomalous observations, whereas lower probabilities yield higher scores for normal observations. The two class scores are combined to rank the candidate locations.

The main contributions of this work are as follows:

- We formulate GNSS interference source localization as ranking candidate transmitter locations using both normal and anomalous ADS-B observations within an identified event interval.
- We develop LFL to rank candidates using event-calibrated radial responses and class-mean log scores, and isolate the effect of normal-observation scoring by varying only the normal-class weight.
- We evaluate LFL across three screening label fields for each of two real events against five baselines, and perform semi-synthetic experiments preserving measured trajectories to examine sensitivity to label errors, sparse source-related anomalies, observation geometry, and departures from the assumed radial response.

Section II defines the observations and localization problem. Section III presents LFL. Section IV reports the experiments and discusses applicability. Section V concludes the paper, and the Appendix provides supplementary simulation details.

## II. ADS-B Event Representation and Localization Problem

Fig. 1 illustrates how the effects of GNSS interference are reflected in ADS-B observations. The localization input consists of observations from the confirmed event interval, each with its reception time, reported position, and normal or anomalous label. The objective is to estimate the position of the interference transmitter from the spatial distribution of these labeled observations.

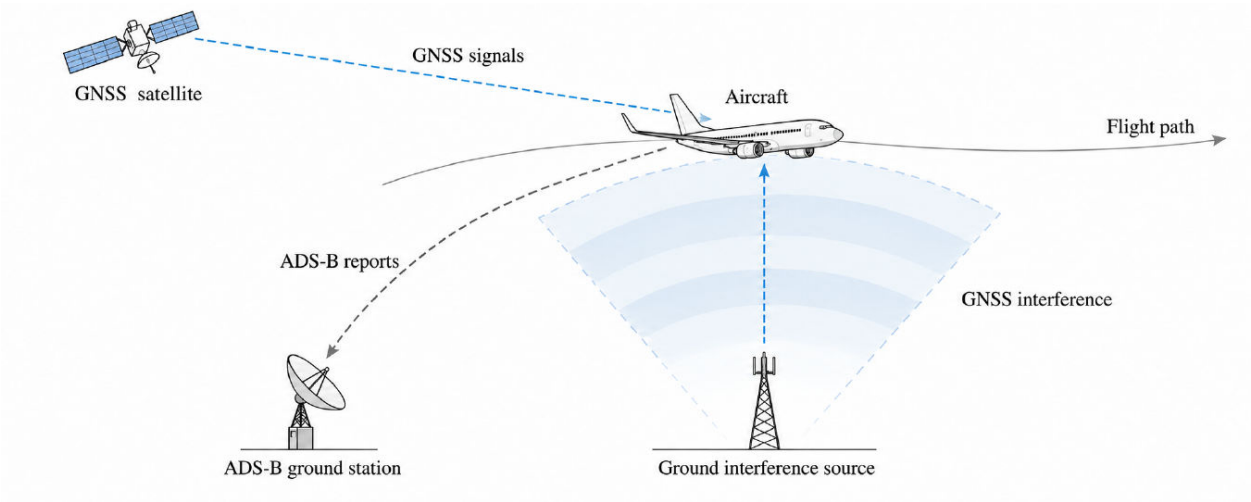

**Fig. 1** GNSS interference affecting aircraft navigation and its observation through ADS-B

### A. Event-Conditioned ADS-B Observations

Each decoded ADS-B record is treated as one observation. Reception time, reported position and altitude, and an aircraft or track identifier are recorded for each observation, together with available velocity, track angle, and navigation-quality indicators. NIC is used to assess the integrity of the reported horizontal position (Federal Aviation Administration 2015). Observations with NIC values below 7 are flagged for low reported position integrity (Liu et al. 2022). Along each time-ordered flight trajectory, changes in position, speed, altitude, and track angle are examined for kinematic consistency as additional evidence for interference screening.

The dataset of labeled ADS-B observations retained from the confirmed event interval $\mathcal{T} = [T_0, T_1]$ is defined as

$$\mathcal{D} = \{(\boldsymbol{\ell}_i, h_i, t_i, a_i, y_i)\}_{i=1}^{N}, \qquad t_i \in \mathcal{T}. \tag{1}$$

Here, $N$ is the number of retained observations, and $\mathcal{I} = \{1, \ldots, N\}$ is their index set. The horizontal geodetic position used for localization is denoted by $\boldsymbol{\ell}_i = [\phi_i, \lambda_i]^{\mathsf{T}}$, where $\phi_i$ and $\lambda_i$ are latitude and longitude, respectively. For observations whose position jumps are corrected during preprocessing, the corrected coordinates are used. Otherwise, the original reported coordinates are retained. The remaining entries are the reported altitude $h_i$, reception time $t_i$, aircraft or track identifier $a_i$, and screening label $y_i$.

The screening label for observation $i$ is defined as

$$y_i = \begin{cases} 1, & \text{observation labeled anomalous,} \\ 0, & \text{observation labeled normal.} \end{cases} \tag{2}$$

The corresponding index sets and observation counts are defined as

$$\begin{aligned} \mathcal{I}_{\mathrm{A}} &= \{i \in \mathcal{I}: y_i = 1\}, N_{\mathrm{A}} = |\mathcal{I}_{\mathrm{A}}|, \\ \mathcal{I}_{\mathrm{N}} &= \{i \in \mathcal{I}: y_i = 0\}, N_{\mathrm{N}} = |\mathcal{I}_{\mathrm{N}}|. \end{aligned} \tag{3}$$

The screening rules used for the real events are specified in Section IV-A. The labeled observations are discrete spatial samples distributed unevenly along the observed flight trajectories. Both classes may be present on the same track or on neighboring routes.

## B. Source-Localization Formulation

A single ground interference emitter is assumed to exist within the prescribed search region $\Omega$ and to remain approximately stationary during the event interval $\mathcal{T}$. Its unknown horizontal position is denoted by $\boldsymbol{s}_0 \in \Omega$. The search region is divided into grid cells, and the grid nodes are used as candidate locations:

$$\mathcal{S} = \{\boldsymbol{s}_m\}_{m=1}^{M}, \qquad \boldsymbol{s}_m = [\phi_m^{(s)}, \lambda_m^{(s)}]^{\mathsf{T}} \in \Omega. \tag{4}$$

Here, $M$ is the number of candidate locations, and $\boldsymbol{s}_m$ stands for the $m$th candidate location. The quantities $\phi_m^{(s)}$ and $\lambda_m^{(s)}$ are its latitude and longitude, respectively.

For a candidate source location $\boldsymbol{s} \in \mathcal{S}$ and the $i$th ADS-B observation, the horizontal geodesic distance is defined as

$$r_i(\boldsymbol{s}) = d_{\mathrm{geo}}(\boldsymbol{\ell}_i, \boldsymbol{s}), \tag{5}$$

where $d_{\mathrm{geo}}(\cdot,\cdot)$ denotes geodesic distance on the Earth’s surface. For each candidate, the probability of an anomalous label is modeled as a function of this distance.

Candidates are ranked by their agreement with the observed labels. For the given dataset $\mathcal{D}$, this agreement is measured by the score $F(\boldsymbol{s})$. The score is evaluated on the valid set $\mathcal{S}_{\mathrm{valid}}(\mathcal{D}) \subseteq \mathcal{S}$, which contains candidates that satisfy the response construction and parameter conditions in Section III-A. For a nonempty valid set, the source estimate is given by

$$\hat{\boldsymbol{s}} = \mathrm{center}\left[\underset{\boldsymbol{s} \in \mathcal{S}_{\mathrm{valid}}(\mathcal{D})}{\arg\max} F(\boldsymbol{s})\right], \tag{6}$$

where $\mathrm{center}$ returns the mean latitude and longitude of the maximizing candidates. The score is defined in Section III-B.

# III. Label-Field Log-Score Localization

In LFL, candidate transmitter locations are compared according to how well a radial anomaly-probability response centered at each candidate agrees with both normal and anomalous ADS-B observations. The response is calibrated from anomaly proportions estimated at different distances from the candidate within each event. For candidates with valid responses, a mean log score is computed for each label class, and the two class scores are combined for ranking.

## A. Candidate-Centered Response Construction

For each candidate location $\boldsymbol{s}$, the interference transmitter is assumed to be at that location. The probability that an ADS-B observation is labeled anomalous is modeled as decreasing with horizontal distance from $\boldsymbol{s}$.

All anomalous observations in the labeled dataset $\mathcal{D}$ are retained. To limit computation, $N_{N,s}$ of the $N_N$ normal observations are sampled uniformly without replacement, forming the sampled normal index set $\tilde{\mathcal{I}}_N$. The retained set $\mathcal{J} = \mathcal{I}_A \cup \tilde{\mathcal{I}}_N$ is shared by all candidates within a localization run. To account for subsampling, radial anomaly proportions are estimated via Horvitz–Thompson inverse inclusion weights (Horvitz and Thompson 1952): $\omega_i = 1$ for $i \in \mathcal{I}_A$ and $\omega_i = N_N/N_{N,s}$ for $i \in \tilde{\mathcal{I}}_N$.

To construct the radial profile, the retained observations are binned by their distances $r_i(\boldsymbol{s})$. A bin width of $\Delta r = 10$ km is used to estimate the anomaly proportion over successive distance intervals (Fig. 2). Narrower bins provide finer radial resolution but generally contain fewer observations. To simplify notation, $(\boldsymbol{s})$ is not written explicitly for these quantities.

The $b$th bin contains observations at distances in $[(b-1)\Delta r, b\Delta r)$. The index set of the observations in this bin is denoted by $\mathcal{B}_b$, and the bin-center distance is $c_b = (b - 1/2)\Delta r$. A bin is considered supported if it contains at least 20 retained observations (Table 1). This minimum prevents a few observations on a sparsely sampled route from determining the anomaly proportion for an entire bin. For each supported bin, the anomaly proportion is estimated as the weighted mean of its labels:

$$p_b = \frac{\sum_{i \in \mathcal{B}_b} \omega_i y_i}{\sum_{i \in \mathcal{B}_b} \omega_i}. \tag{7}$$

Nonuniform sampling along flight routes can leave gaps between supported bins. These gaps are filled by linear interpolation. To reduce bin-to-bin fluctuations before response calibration, the available values from bins $b - 2$ to $b + 2$ are then averaged with equal weights. The resulting smoothed profile $f_b$ extends from the first supported bin to the last.

For each candidate location, the smoothed value $f_1$ in the first distance bin represents the local anomaly proportion. The event-wide proportion $\hat{p}_0 = N_{\mathrm{A}}/N$ provides a common reference. Calibration requires a supported first bin so that the local estimate is based on nearby observations. To model a decrease with distance, $f_1$ must exceed $\hat{p}_0$ by more than the tolerance specified in Table 1.

The radial profile provides discrete estimates of anomaly proportions within distance bins. For observation-level scoring, a logistic response approximates this profile as a smooth, decreasing function of horizontal distance from the candidate source. For observation $i$ and candidate location $\boldsymbol{s}$, the modeled probability of an anomalous label is

$$\pi_i(\boldsymbol{s}) = \hat{p}_0 + \frac{f_1 - \hat{p}_0}{1 + \exp[(r_i(\boldsymbol{s}) - \hat{r}_{50})/\hat{w}]}. \tag{8}$$

Here, $\hat{r}_{50}$ is the distance at which the probability equals the mean of $f_1$ and $\hat{p}_0$. The parameter $\hat{w} > 0$ controls how rapidly the probability decreases with distance. In this model, $f_1$ and $\hat{p}_0$ set the upper and lower asymptotes, respectively.

The first-bin anomaly proportion depends on the candidate location. To use common relative calibration levels across candidates, the smoothed profile is normalized by the difference between the first-bin anomaly proportion and the event-wide baseline: $u_b = (f_b - \hat{p}_0)/(f_1 - \hat{p}_0)$. This maps the first-bin proportion to 1 and the event-wide baseline to 0.

The transition is calibrated at two levels of the normalized profile, $1 - q = 0.8$ and $q = 0.2$. These levels lie on opposite sides of the midpoint and away from the flat tails of the logistic curve. Starting from the first bin, let $r_{1-q}$ and $r_q$ denote the center distances of the first supported bins where $u_b$ falls to or below the respective levels. On the logistic curve, the two levels are symmetric about its midpoint. Their mean distance therefore estimates the transition midpoint, and their separation determines the transition width. When both distances are available and distinct,

$$\begin{aligned} \hat{r}_{50} &= \frac{r_{1-q} + r_q}{2}, \\ \hat{w} &= \frac{r_q - r_{1-q}}{2\ln[(1-q)/q]}. \end{aligned} \tag{9}$$

If the two crossings cannot be distinguished, calibration first looks for two adjacent supported bins at or below the normalized midpoint of 0.5. When the two crossing distances do not determine the transition width, the fallback rule in Table 1 sets it from the estimated midpoint and the bin width. A candidate is retained for scoring if calibration succeeds and the fitted parameters satisfy the bounds in Table 1.

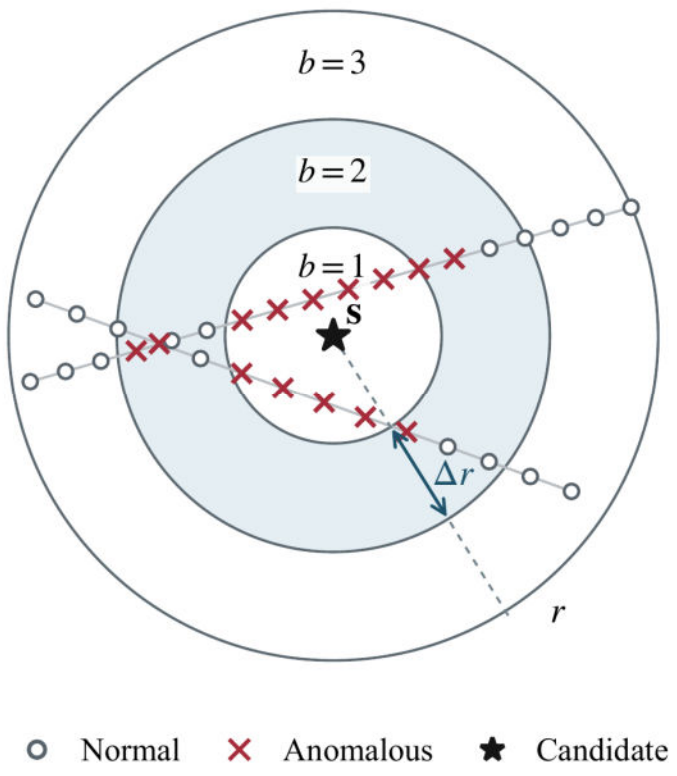

**Fig. 2** Radial bins centered on candidate $\boldsymbol{s}$. The shaded annulus has width $\Delta r$. Observation positions are schematic

**Table 1**
Fixed implementation settings for LFL.

| Component | Fixed setting |
| --- | --- |
| Normal-observation sampling | For semi-synthetic experiments, $N_{\mathrm{N,s}} = \min(RN_{\mathrm{A}}, N_{\mathrm{N}})$, where $R \in \{5,10,20\}$ is the target normal-to-anomalous sampling ratio. The real-event sampling protocol is given in Section IV-A. |
| Radial profile | Bin width $\Delta r = 10$ km; at least 20 retained observations per supported bin; five-bin centered average over available values from $b - 2$ to $b + 2$ |
| First-bin requirements | Calibration is performed only if the first bin is supported and $f_1 - \hat{p}_0 > 10^{-5}$ |
| Calibration levels | Lower and upper normalized levels of $q = 0.2$ and $1 - q = 0.8$, respectively |
| Fallback calibration | Starting from the first bin, find the first pair of adjacent bins $b, b + 1$ that are both originally supported and satisfy $u_b, u_{b+1} \leq 0.5$. Set $\hat{r}_{50} = c_b$. If no such pair is found, set $\hat{r}_{50} = r_q$. Exclude the candidate if $r_q$ is also unavailable. Set $\hat{w} = \hat{r}_{50}/4 + \Delta r/2$ |
| Response admissibility | $10 \text{ km} \leq \hat{r}_{50} \leq 800 \text{ km}$ and $\hat{w} \geq 10^{-3}$ km |
| Log-score evaluation | Probabilities clipped to $[10^{-12}, 1 - 10^{-12}]$ before taking logarithms |

## B. Class-Normalized Candidate Scoring and Source Estimation

For each valid candidate transmitter location, the calibrated response in (8) gives the predicted probability of an anomalous label as a function of distance from that candidate. To compare candidates, each response is scored against the same labeled observations used for calibration. Using the logarithmic scoring rule (Gneiting and Raftery 2007), higher predicted anomaly probabilities reward anomalous observations (*positive evidence*) while penalizing normal observations (*negative evidence*).

Normal observations typically outnumber anomalous observations. A pooled score can therefore give the majority class greater influence (He and Garcia 2009). The log scores are averaged within each class so that class size alone does not determine its weight in the total score. The sampling weights cancel in each mean because they are constant within a class. Before scoring, the predicted probabilities are clipped to the bounds in Table 1 to keep the logarithms finite. With $\tilde{\pi}_i(\boldsymbol{s})$ denoting the clipped probability, the two class scores are

$$
\begin{aligned}
F_+(\boldsymbol{s}) &= \frac{1}{N_{\mathrm{A}}} \sum_{i \in \mathcal{I}_{\mathrm{A}}} \log \tilde{\pi}_i(\boldsymbol{s}), \\
F_-(\boldsymbol{s}) &= \frac{1}{N_{\mathrm{N,s}}} \sum_{i \in \tilde{\mathcal{I}}_{\mathrm{N}}} \log \left[1 - \tilde{\pi}_i(\boldsymbol{s})\right].
\end{aligned}
\tag{10}
$$

The two class means give the total score for candidate $\boldsymbol{s}$:

$$
F_\eta(\boldsymbol{s}) = F_+(\boldsymbol{s}) + \eta F_-(\boldsymbol{s}), \qquad \eta \geq 0. \tag{11}
$$

The weight $\eta$ controls the contribution of the normal-class score to candidate ranking. The default score, $F(\boldsymbol{s}) = F_1(\boldsymbol{s})$, assigns equal coefficients to the two class means. At $\eta = 0$, only the anomalous-class score enters the ranking.

For two valid candidates $\boldsymbol{s}_1$ and $\boldsymbol{s}_2$, the score difference is

$$
\begin{aligned}
F_\eta(\boldsymbol{s}_1) - F_\eta(\boldsymbol{s}_2) = {} & [F_+(\boldsymbol{s}_1) - F_+(\boldsymbol{s}_2)] \\
& + \eta [F_-(\boldsymbol{s}_1) - F_-(\boldsymbol{s}_2)].
\end{aligned}
\tag{12}
$$

For fixed observations and calibrated responses, the ranking is unchanged for all $\eta \geq 0$ if both class scores favor the same candidate. If the classes favor different candidates, the candidate preferred by the normal observations takes the lead when its weighted gain in $F_-$ exceeds its loss in $F_+$.

The transmitter position is estimated by maximizing $F(\boldsymbol{s})$ over $\mathcal{S}_{\mathrm{valid}}(\mathcal{D})$ according to (6). If several candidates share the highest score, their latitudes and longitudes are averaged. If no candidate is valid, no position estimate is reported.

Algorithm 1 summarizes the procedure for the default weight $\eta = 1$. With a fixed number of radial bins and a fixed smoothing window, evaluating $M$ candidates using $|\mathcal{J}|$ retained observations takes $O(M|\mathcal{J}|)$ time.

**Algorithm 1.** Label-field log-score localization

**Require:** Labeled observations $\mathcal{D}$, candidate grid $\mathcal{S}$, normal sample size $N_{\mathrm{N,s}}$, and settings in Table 1

**Ensure:** Source estimate and valid candidate scores, or localization unavailable

Draw $N_{\mathrm{N,s}}$ normal indices uniformly without replacement to form $\tilde{\mathcal{I}}_{\mathrm{N}}$
Set $\mathcal{J} = \mathcal{I}_{\mathrm{A}} \cup \tilde{\mathcal{I}}_{\mathrm{N}}$ and assign weights $\omega_i$
Set $\hat{p}_0 = N_{\mathrm{A}}/N$ and $\mathcal{S}_{\mathrm{valid}}(\mathcal{D}) \leftarrow \varnothing$
**for** each candidate $\boldsymbol{s} \in \mathcal{S}$ **do**
  Compute $r_i(\boldsymbol{s})$ for $i \in \mathcal{J}$ and form bins $\mathcal{B}_b$
  Identify supported bins; skip $\boldsymbol{s}$ if bin 1 is unsupported
  Estimate $p_b$ in supported bins using (7)
  Interpolate gaps between supported bins and smooth to obtain $f_b$
  Skip $\boldsymbol{s}$ unless $f_1 - \hat{p}_0$ exceeds the prescribed tolerance
  Set $u_b = (f_b - \hat{p}_0)/(f_1 - \hat{p}_0)$
  Record $r_{1-q}$ and $r_q$ at the first supported bin centers with $u_b \leq 1 - q$ and $u_b \leq q$, respectively
  Use (9) if both distances exist and differ; otherwise use the fallback rule in Table 1
  **if** calibration succeeds and the parameters are admissible **then**
    Compute $\pi_i(\boldsymbol{s})$ using (8) and clip it to obtain $\tilde{\pi}_i(\boldsymbol{s})$ for $i \in \mathcal{J}$
    Compute $F_+$ and $F_-$ using (10); set $F(\boldsymbol{s}) = F_+(\boldsymbol{s}) + F_-(\boldsymbol{s})$
    Set $\mathcal{S}_{\mathrm{valid}}(\mathcal{D}) \leftarrow \mathcal{S}_{\mathrm{valid}}(\mathcal{D}) \cup \{\boldsymbol{s}\}$
  **end if**
**end for**
**if** $\mathcal{S}_{\mathrm{valid}}(\mathcal{D}) = \varnothing$ **then**
  Return localization unavailable
**end if**
Return $\hat{\boldsymbol{s}}$ from (6) using $F(\boldsymbol{s})$ over $\mathcal{S}_{\mathrm{valid}}(\mathcal{D})$, and the valid candidate scores

## IV. Experimental Evaluation

The experimental evaluation is organized around three progressive objectives that characterize the accuracy, internal mechanism, and operating boundaries of LFL. Following the data and evaluation protocol in Section IV-A, we first benchmark LFL against baseline methods on two real-world events and six controlled semi-synthetic settings (Section IV-B) to assess overall localization accuracy and trial-to-trial stability, while revealing how screening stringency affects real-event estimates. Second, we vary only the normal-class weight $\eta$ under fixed calibrated responses (Section IV-C) to isolate the causal contribution of normal-observation scoring and identify when excessive weighting or near-source mislabeling leads to over-penalization. Third, we explain these field-dependent behaviors and map LFL’s operational limits (Section IV-D) by testing label contrast under screening errors, sparsity, and observation volume, as well as spatial identifiability under route geometry, directional effects, and nonradial response mismatches. Finally, Section IV-E synthesizes these findings into practical applicability considerations and evaluates an altitude-aware horizon-masked variant.

## A. Experimental Data and Evaluation Protocol

Two confirmed GNSS interference events are used for real-event evaluation. For both events, reference transmitter locations were identified by the relevant authorities following flight-crew reports of GNSS anomalies. The first event occurred in northern China and is referred to as the Huabei event. Its observations span $34.72^\circ$–$43.90^\circ\mathrm{N}$ and $108.90^\circ$–$122.06^\circ\mathrm{E}$. The confirmed 02:00–09:00 interval is used for localization, and the reference location is $39.910632^\circ\mathrm{N}, 116.434685^\circ\mathrm{E}$. The second event is anonymized and is evaluated using observations within its confirmed interval and its verified reference location. Its specific date, region, interval, and coordinates are withheld under disclosure restrictions. For both datasets, duplicate records and observations with invalid positions or timestamps or implausible altitudes are removed before analysis. Position jumps identified in the original trajectories are corrected before localization. Anomaly labels are assigned using the original navigation-quality and trajectory evidence and retained after position correction. The corrected positions are then used for distance calculation and localization.

Three label fields are constructed from the same retained observations to assess how screening criteria affect localization. The quality-degradation field ($\mathrm{Q}$) applies the navigation-quality criterion in Table 2 (finite archive-provided NIC or Navigation Uncertainty Category (NUC) below 7). The composite field $W$ retains $Q$ anomalies with additional evidence of reporting discontinuity or kinematic inconsistency. The strong composite field $S$ retains $W$ anomalies that meet the weighted-severity threshold in the same table. All remaining observations in each field are labeled normal. The anomalous sets are therefore nested:

$$\mathcal{I}_{\mathrm{A}}^{(S)} \subseteq \mathcal{I}_{\mathrm{A}}^{(W)} \subseteq \mathcal{I}_{\mathrm{A}}^{(Q)}. \tag{13}$$

The labels in each field remain fixed during localization. For each real-event label field, the target sampling ratio is ten normal observations per anomalous observation, with a maximum of 120,000 normal observations. If fewer normal observations are available, all are retained.

**Table 2**
Fixed screening rules for real-event ADS-B observations.

| Component | Screening rule |
| --- | --- |
| Quality degradation | Finite archive-provided NIC or NUC below 7 |
| Reporting continuity | Time interval between consecutive observations greater than 12 s |
| Horizontal consistency | Implied speed greater than 900 kt or 2.8 times the track-median speed |
| Vertical consistency | Absolute vertical rate greater than 6500 ft/min |
| Directional consistency | Absolute turn rate greater than 8 deg/s |
| Prediction consistency | Normalized squared innovation of a constant-velocity Kalman filter for horizontal position (Piché 2016): 9.21 and 13.82 (99th and 99.9th percentiles of $\chi_2^2$). |
| Severity weights | Quality 1.5; gap 1.2; motion 1.5; turn 0.8. With a gap, motion, or turn flag, add 0.6 above 9.21 and a further 0.8 above 13.82. |
| Strong-field threshold | Weighted severity score of at least 3.0 |
| Endpoint handling | First and last three observations of each track excluded from behavioral flags |

Fig. 3 shows the daily variation in the anomalous-observation fraction and the number of tracks containing anomalous observations for Huabei.

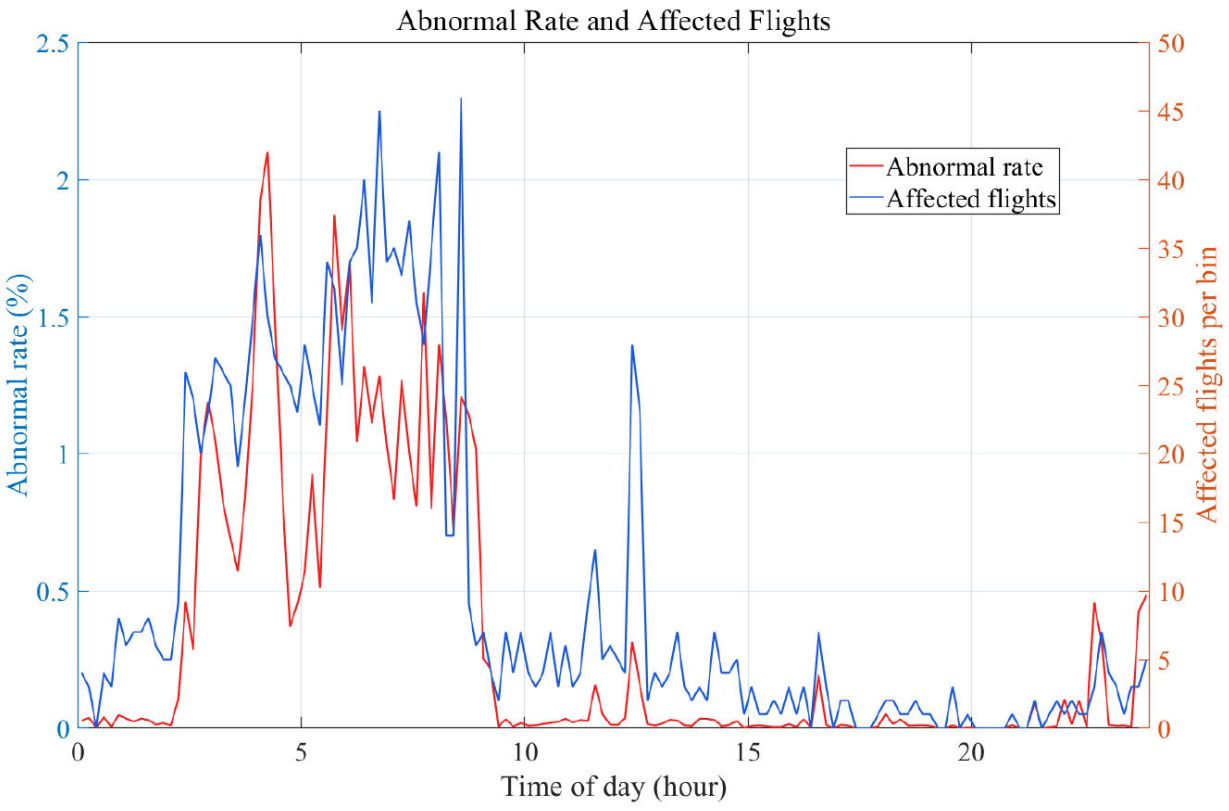

**Fig. 3** Daily variation in the anomalous-observation fraction and number of tracks containing anomalous observations for Huabei. Localization uses the confirmed 02:00–09:00 interval

The real events provide reference transmitter locations for evaluating localization, but the interference status of individual observations is not independently known. The semi-synthetic experiments retain measured flight trajectories and place a simulated transmitter at a known location. Each observation’s affected state is generated first, followed by its screening label. This separates the spatial effects of the source from screening errors while preserving the observed flight geometry.

The trajectory dataset contains 1,721,552 ADS-B observations from 914 aircraft recorded between 20:00 and 24:00 on June 6, 2024. The observations span approximately $24.35^\circ$–$36.35^\circ$N and $106.24^\circ$–$118.24^\circ$E. NIC equals 8 for 99.26% of observations and 7 for the remaining 0.74%. The observation region was free of GNSS interference during this interval. These observations provide the baseline trajectories for label generation. Table 3 summarizes the datasets and the real-event anomalous-observation counts.

**Table 3**
Datasets and real-event anomalous-observation counts. The third column reports tracks for the real events and aircraft for the semi-synthetic trajectory baseline.

| Dataset | Observations | Tracks or aircraft | $Q$ | $W$ | $S$ |
| --- | --- | --- | --- | --- | --- |
| Huabei event | 5,987,546 | 1,668 | 36,511 | 2,173 | 645 |
| Anonymized event | 8,639,029 | 2,561 | 17,785 | 3,200 | 739 |
| Semi-synthetic trajectories | 1,721,552 | 914 | – | – | – |

Five search centers are selected within the traffic network to represent different observation densities and directional coverage. Each center defines a $320 \times 320$ km search square with $161 \times 161$ candidate locations at a 2-km spacing, within which one simulated source is placed off-center (sources S1–S5). For each source, a fixed observation pool is sampled within a horizontal radius of $650$ km to supply nearby and distant observations, and both pool and grid remain fixed across generating conditions (source coordinates and pool sizes are listed in Appendix A).

Labels are generated in two stages. First, the reference Weibull response varies with slant distance—zero outside the modeled radio horizon, parameterized by decay exponent $\nu$ and pool-specific transition scale $d_{50}^{\mathrm{gen}}$ defined as the $q_{d50}$ slant-distance quantile among line-of-sight observations—and is scaled into affected-state probabilities $p_{x,i}$ with pool mean $\rho_x$. Latent states are sampled as $x_i \sim \mathrm{Bern}(p_{x,i})$, where $x_i = 1$ denotes an affected observation and $x_i = 0$ an unaffected observation. Second, screening labels are generated from these states using a class-conditional label-noise model (Frenay and Verleysen 2014):

$$\Pr(y_i = 1 \mid x_i) = \begin{cases} \alpha, & x_i = 1, \\ \beta, & x_i = 0. \end{cases} \tag{14}$$

Here, $\alpha$ is the probability that an affected observation is labeled anomalous, $1 - \alpha$ is the missed-detection probability, and $\beta$ is the source-independent false-positive probability. Random draws are conditionally independent across observations. Appendix B defines the spatial responses and probability scaling.

Baseline comparisons and normal-score ablations use six generating settings, M1–M6, with the fixed observation pools and candidate grids, varying the affected fraction $\rho_x$, slant-distance quantile $q_{d_{50}}$, and Weibull decay exponent $\nu$ (Appendix B). The screening probabilities are fixed at $\alpha = 0.8$ and $\beta = 5 \times 10^{-4}$, source effects span all azimuths, and the target normal-to-anomalous sampling ratio is 20; five label realizations per source give 25 trials per setting. Sensitivity tests use a common reference configuration with the same screening probabilities, $\rho_x = 0.005$, $(q_{d_{50}}, \nu) = (0.35, 1.5)$, omnidirectional effects, and a target sampling ratio of 10, varying label-error probabilities, $\rho_x$, normal-sample size, directionality, or response structure one factor at a time over ten realizations per source (50 trials per condition). Observation-pool comparisons use M5 with ten additional label realizations per source (seeds 11–20). Within each trial, $\eta \in \{0, 0.5, 1\}$ is compared using identical labels, normal samples, candidate grids, and calibrated responses, using the same random draws for latent states and screening errors across generating conditions per source and seed.

Five baselines are used for the real-event comparisons. The anomalous-observation centroid returns the mean horizontal position of anomalous observations. Convex-cone fitting follows Dacus et al. (2023) to fit the affected airspace using anomalous-observation positions and altitudes, taking the horizontal apex as the source estimate (source height fixed at 30 m). Weighted nonlinear least squares (WNLS) follows Liu et al. (2025a) to jointly estimate source position and effective transmit power from original navigation-quality values under a prescribed propagation and receiver-response model (evaluated once per event). The two remaining grid baselines are LOS-only, which scores each candidate by the number of anomalous observations within its altitude-dependent radio horizon, and the Bernoulli spatial scan (Kulldorff 1997), which searches candidate centers and radii of 10–500 km to compare anomaly proportions inside and outside circular windows. Semi-synthetic comparisons use the centroid, LOS-only, and the Bernoulli scan.

Within each event or trial, LOS-only, the Bernoulli spatial scan, and LFL share the candidate search region and 2-km grid, and all three resolve tied maxima identically using the symmetric centering rule in (6); the scan and LFL also share identical labels, normal samples, and sampling weights.

Real-event localization is evaluated by the geodesic distance to the verified reference transmitter location $\boldsymbol{s}_{\mathrm{ref}}$:

$$D_{\mathrm{ref}} = d_{\mathrm{geo}}(\hat{\boldsymbol{s}}, \boldsymbol{s}_{\mathrm{ref}}). \tag{15}$$

These distances are reported to the nearest 0.1 km. For semi-synthetic trials, localization error is the geodesic distance to the known simulated source, summarized by the median and interquartile range (IQR) for each condition (and separately per source in the observation-pool comparison). For score ablation, within-trial error reduction is calculated as the error at $\eta = 0$ minus that at $\eta = 1$, summarized by its median.

## B. Comparative Localization Performance

We first evaluate overall localization accuracy and stability against the baseline methods in the two real events under the three screening fields. Fig. 4 shows the Huabei label fields for the same event interval and map extent. Anomalous observations follow flight routes, while the stricter $W$ and $S$ criteria retain anomalies on fewer tracks. Table 4 reports the distances to the corresponding reference transmitter locations for both events.

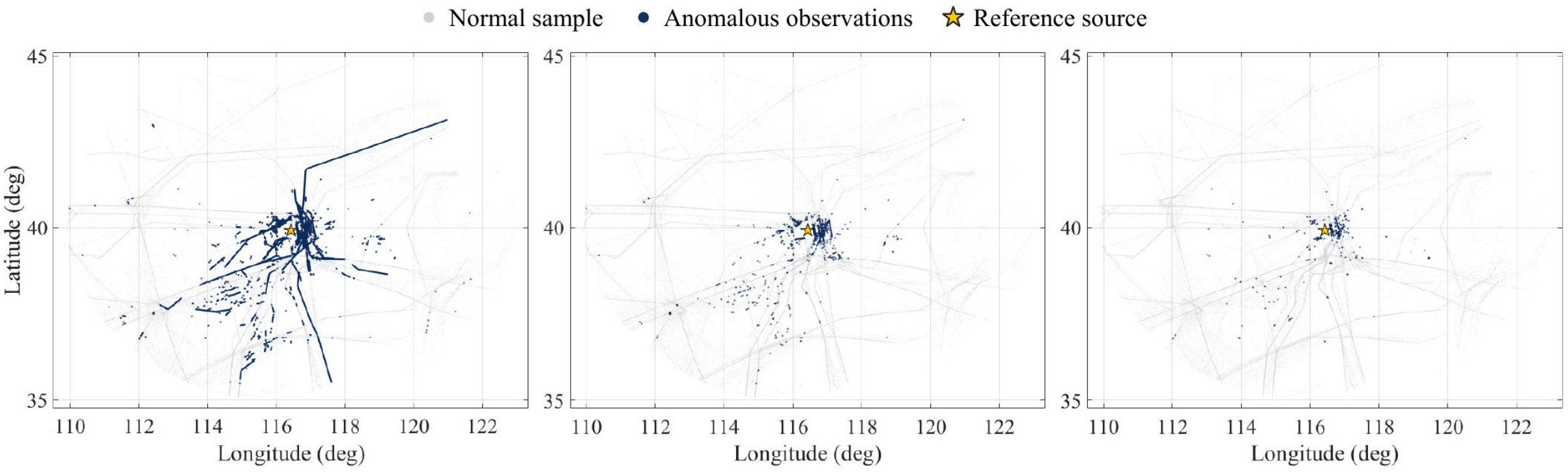

**Fig. 4** Huabei label fields during the confirmed 02:00–09:00 event interval. From left to right: $Q$, $W$, and $S$. All three maps use the same extent, marker scale, and sample of normal observations

**Table 4**
Geodesic distance to the reference transmitter location for each real-event label field. All values are in kilometers. The default LFL setting is $\eta = 1$.

| Event | Field | Centroid | Convex cone | WNLS | B. scan | LOS-only | LFL, $\eta = 0$ | LFL, $\eta = 0.5$ | LFL, $\eta = 1$ |
| --- | --- | --- | --- | --- | --- | --- | --- | --- | --- |
| | $Q$ | 48.5 | 61.7 | | 24.8 | 28.7 | 20.2 | 10.3 | 11.4 |
| Huabei | $W$ | 29.4 | 60.2 | 95.8 | 16.7 | 21.9 | 11.1 | 9.8 | 13.1 |
| | $S$ | 15.1 | 74.9 | | 50.0 | 14.5 | 5.6 | 14.7 | 15.3 |
| | $Q$ | 161.1 | 114.6 | | 30.4 | 17.8 | 56.4 | 40.7 | 9.9 |
| Anonymized | $W$ | 38.8 | 195.4 | 36.1 | 17.1 | 17.0 | 103.6 | 14.7 | 9.4 |
| | $S$ | 16.1 | 48.0 | | 23.7 | 12.0 | 106.2 | 28.2 | 16.5 |

WNLS is evaluated once per event using the original quality values. The LFL columns share labels, normal samples, candidate grids, and calibrated responses, and differ only in $\eta$. B. scan denotes the Bernoulli spatial scan.

With the default $\eta = 1$, LFL gives smaller reference distances than all five baselines in the four $Q$- and $W$-field cases. In both $S$ fields, the centroid and LOS-only give smaller distances than default LFL. The centroid and LFL have similar reference distances in these fields: 15.1 versus 15.3 km for Huabei and 16.1 versus 16.5 km for the anonymized event. Across the six event–label-field combinations, the median reference distance is 12.3 km for default LFL, 17.4 km for LOS-only, and 24.3 km for the Bernoulli scan.

Stricter screening reclassifies some anomalous observations as normal within the same underlying dataset. For LFL, this changes both the radial profiles used for response calibration and the observations contributing to each class-mean score. When sampled for scoring, the reclassified observations penalize candidates that assign them high anomaly probabilities. In both events, the centroid moves closer to the reference transmitter location as screening becomes stricter, whereas the default LFL distance does not decrease consistently. The centroid reflects the positions of the retained anomalies, while LFL also responds to the spatial distribution of normal labels. Screening therefore affects localization through changes in both the anomalous support and the normal-label constraints around candidate locations.

The methods are next compared under the controlled generating settings M1–M6 (Fig. 5). With the default $\eta = 1$, LFL achieves median localization errors of 7.64–15.19 km, lower than those of the centroid and Bernoulli scan in all six settings.

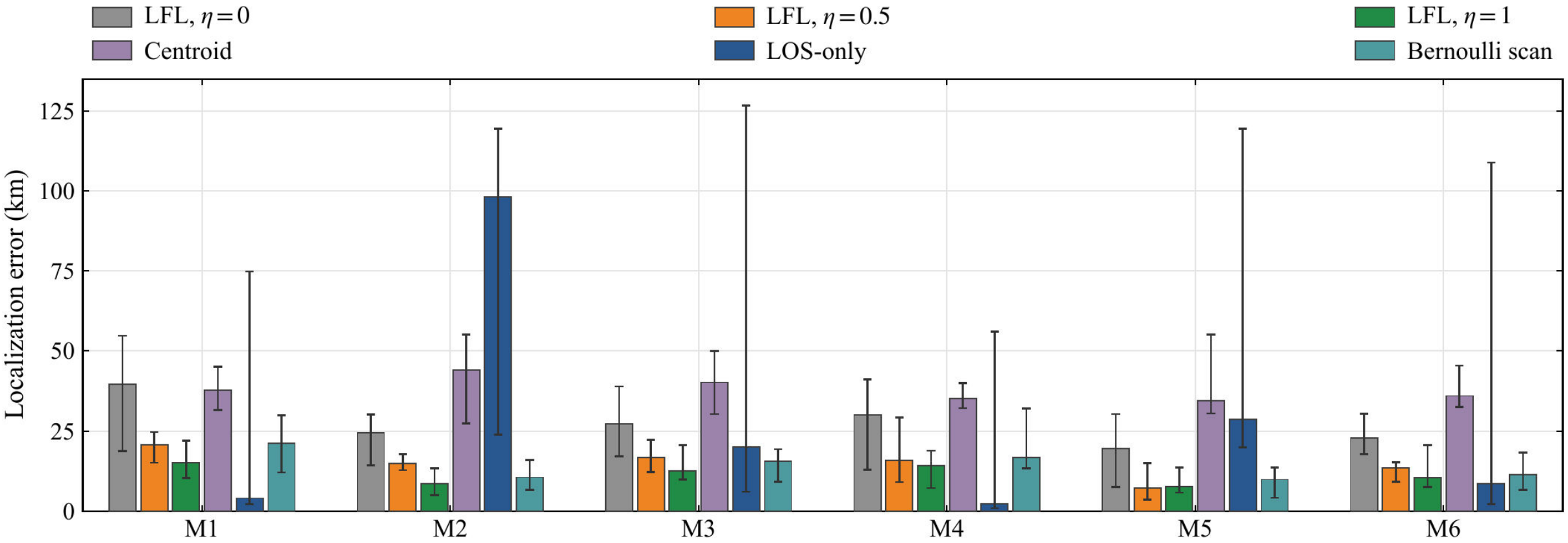

**Fig. 5** Localization errors under M1–M6. Bars show medians, and error bars span the first to third quartiles over 25 trials per setting, with five label realizations at each of five source locations

Although LOS-only achieves lower median errors than LFL in M1, M4, and M6, LFL maintains a substantially narrower IQR in every setting—even under identical symmetric tie resolution (e.g., 10.42–22.02 km for LFL versus 2.23–74.68 km for LOS-only in M1). Because LOS-only maximizes a discrete binary horizon count, isolated anomalies or sparse coverage near the horizon perimeter can induce wide trial-to-trial error dispersion despite a low median. Together, both the real-event screening shifts and the M1–M6 stability gains point directly to the role of normal observations in candidate ranking; to isolate this mechanism, we next compare identical calibrated responses with and without the normal-class term.

## C. Contribution of Normal-Observation Scoring

Within each M1–M6 trial, only the normal-class weight $\eta$ is varied; the labels, normal sample, candidate grid, and calibrated responses are held fixed. At $\eta = 0$, normal observations still contribute to calibration but not to scoring. Including their score at $\eta = 1$ reduces median localization error in all six settings (Fig. 5). The median within-trial error reduction ranges from 9.63 to 15.26 km.

Under M1–M6, observations near the simulated source are more likely to be labeled anomalous than distant observations. A broad or displaced candidate response can still assign high anomaly probabilities to anomalous observations, but may also assign high probabilities to normal observations. The normal-class score penalizes this disagreement. Among candidates with similar anomalous support, the combined score therefore favors those that also match the spatial distribution of normal labels. This provides an additional spatial constraint beyond the anomalous-class score alone.

In the real events, increasing $\eta$ from 0 to 1 reduces the reference distance in all three anonymized fields and Huabei $Q$, but increases it in Huabei $W$ and $S$ (Table 4). For Huabei $S$, the distance increases from 5.6 to 15.3 km. The normal-class score can therefore have different effects across screening fields derived from the same event. When affected observations are labeled normal, a near-source candidate can receive a lower normal-class score if it assigns high anomaly probabilities to them. A displaced candidate can gain an advantage in this term by predicting lower probabilities at those locations.

In the Huabei $Q$ field, the distance to the reference transmitter location decreased from 20.2 km at $\eta = 0$ to 7.3 km at $\eta = 0.75$, then increased to 11.4 km at $\eta = 1$ (Fig. 6). At $\eta = 1.5$, 2, and 3, the selected locations were all farther from the reference than at $\eta = 1$. Thus, including normal observations in the score improved on the anomaly-only ranking at both $\eta = 0.75$ and $\eta = 1$. At larger weights, better agreement with normal labels outweighed weaker support from anomalous observations, favoring candidates farther from the reference location. Overall, normal-observation scoring consistently improves localization under M1–M6 and four of the six real-event cases, yet can degrade accuracy when strict screening or excessive weighting amplifies normal-class penalties near the source; the next subsection examines the label-quality and spatial-structure conditions governing this behavior.

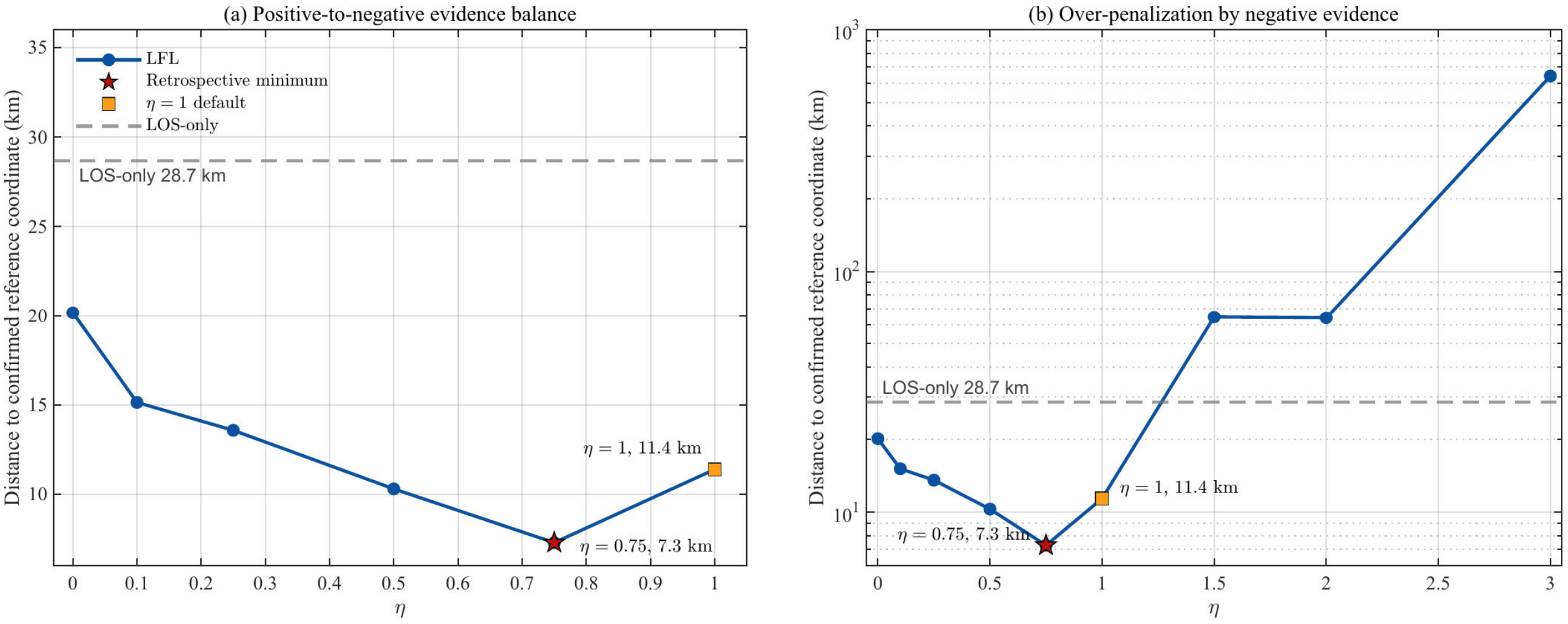

**Fig. 6** Huabei $Q$-field sensitivity to the normal-observation weight: (a) $0 \leq \eta \leq 1$, with LOS-only shown for comparison, and (b) the complete tested range. The ordinate gives the geodesic distance to the reference transmitter location

## D. Sensitivity to Label Quality and Spatial Structure

To explain why normal-observation scoring consistently reduced error across M1–M6 yet behaved differently across the real-event screening fields, and to delineate LFL’s operating boundaries, we examine two governing factors: whether screening and flight-route sampling preserve informative spatial contrast between normal and anomalous observations, and whether a transmitter-centered radial response represents the pattern sampled along those routes. Unless otherwise stated, the median localization errors reported in the text of this subsection are for LFL with $\eta = 1$.

### 1. Label Errors, Anomaly Sparsity, and Sampling

The reference configuration in Section IV-A is used to vary label-error probabilities, the affected fraction, and normal-sample size individually. For spatially constant $\alpha$ and $\beta$, the label-generation model gives

$$\Pr(y_i = 1) = \beta + (\alpha - \beta)p_{x,i}. \tag{16}$$

The term $\beta$ sets a spatially uniform background anomaly probability, while $\alpha - \beta$ scales the differences in affected-state probability between locations. This relation connects screening errors to the spatial contrast used for localization.

For $\beta = 0$, 0.0005, 0.001, and 0.003, median errors are 22.07, 22.00, 23.44, and 24.09 km, respectively (Fig. 7(a)). Including the normal-class score reduces median error relative to $\eta = 0$ at all four levels. Over this range, $\alpha - \beta$ decreases only from 0.800 to 0.797. Most expected spatial contrast is therefore retained as the background level rises, consistent with the limited variation in median error.

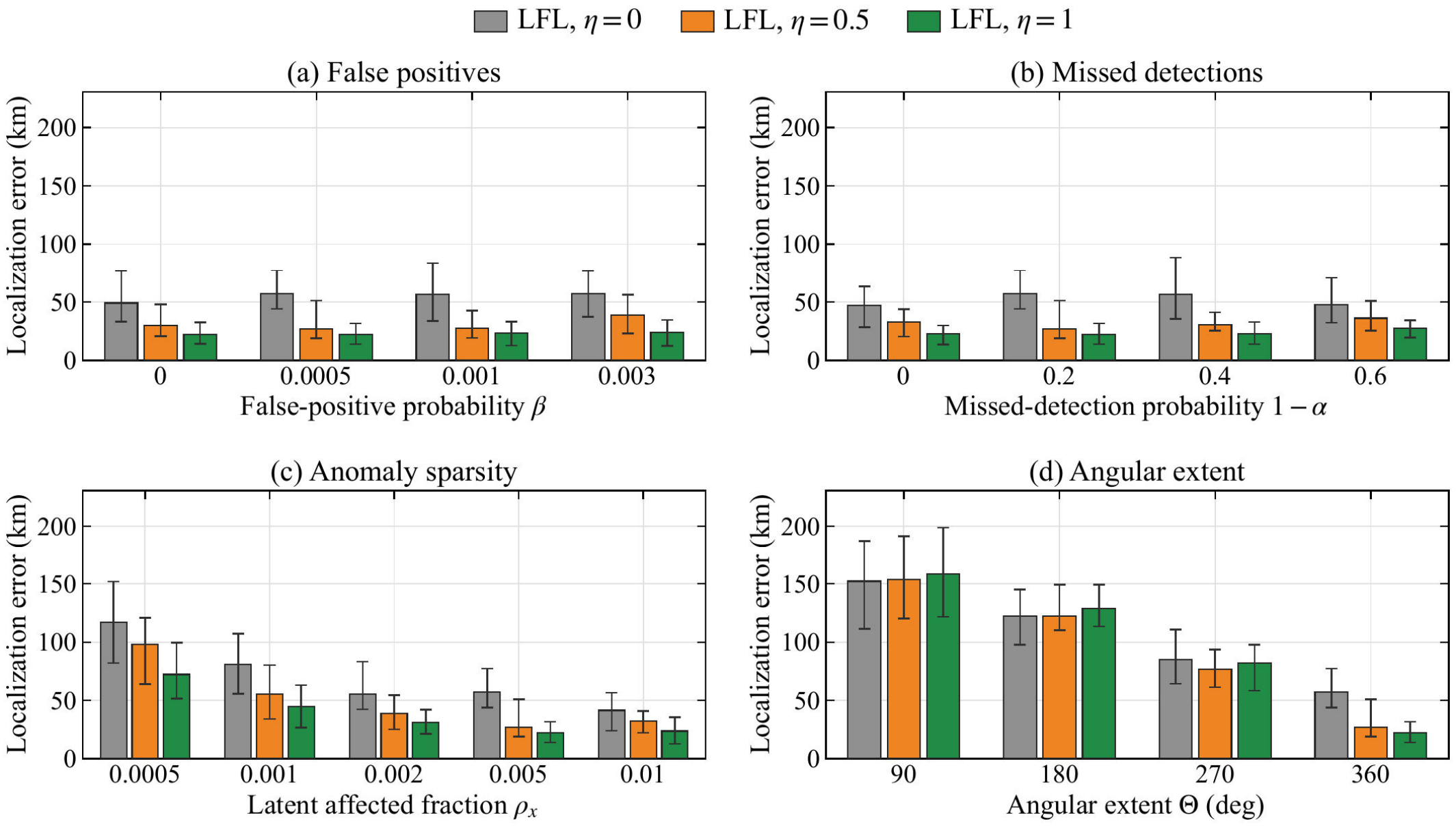

**Fig. 7** LFL sensitivity to (a) false positives, (b) missed detections, (c) the latent affected fraction, and (d) the angular extent of source effects. Bars show medians, and error bars span the first to third quartiles over 50 trials per condition. All panels share a vertical scale. In panel (d), the angular mask changes source effects without removing observations from the pool

Missed detections lower $\alpha$, reducing source-related contrast and assigning normal labels to some affected observations. These labels can penalize candidates near the source. As the missed-detection probability increases from 0 to 0.6, median error rises from 22.68 to 27.55 km (Fig. 7(b)).

Reducing the affected fraction has a larger effect over the tested ranges. As $\rho_x$ decreases from 0.01 to 0.0005, median error increases from 23.74 to 72.30 km (Fig. 7(c)). The expected fractions of pool observations that become source-related anomalous labels and false positives are $\alpha\rho_x$ and $\beta(1 - \rho_x)$, respectively. Reducing $\rho_x$ decreases the former while leaving the latter nearly unchanged. Under the reference screening probabilities, the false-positive share calculated from these expected counts rises from 5.8% to 55.5%. Localization then relies on fewer source-related anomalies among a larger share of unrelated anomalous labels. Together, elevated missed detections and sparse source-related anomalies directly account for the behavior observed under strict real-event screening (such as Huabei $S$), where pruning genuine near-source detections weakens anomalous support while introducing normal-class penalties near the emitter.

Observation sampling changes the amount of data available for calibration and scoring. Target normal-to-anomalous sampling ratios of 5, 10, and 20 give median errors of 24.12, 22.00, and 18.60 km, respectively. This comparison changes the normal sample size while keeping its scoring coefficient fixed. The additional observations enter both response calibration and normal-class score evaluation.

Four nested Huabei $Q$ windows provide a real-event comparison of the observations available within an event (Table 5). The anomaly fraction is the proportion of all observations in a time window that are labeled anomalous. Grouping anomalous observations into 36 equal azimuth sectors around $\boldsymbol{s}_{\mathrm{ref}}$, directional evenness is measured by the normalized Shannon entropy $H_{\mathrm{az}} = -\frac{1}{\ln 36}\sum_{k=1}^{36} \rho_k \ln \rho_k$, where $\rho_k$ is the anomalous share in sector $k$ (higher values indicate more uniform azimuthal coverage). Across the expanding windows, the anomaly count increases from 10,509 to 36,511 and $H_{\mathrm{az}}$ rises from 0.88680 to 0.93475. The default LFL distance decreases from 35.9 to 11.4 km, while LOS-only and $\eta = 0$ vary nonmonotonically. The window comparison therefore reflects changes in observation count, label composition, and spatial coverage.

**Table 5**
Observation-window sensitivity for the Huabei $Q$ field. $D_{ref}$ is reported in kilometers.

| Window | $N_{\mathrm{A}}$ | Anomaly fraction | $H_{\mathrm{az}}$ | LOS-only | LFL, $\eta = 0$ | LFL, $\eta = 0.5$ | LFL, $\eta = 1$ |
|---|---|---|---|---|---|---|---|
| 04:00–06:00 | 10,509 | 0.00816 | 0.88680 | 26.2 | 42.9 | 50.9 | 35.9 |
| 03:00–07:00 | 23,408 | 0.00951 | 0.92880 | 31.3 | 24.8 | 17.6 | 27.0 |
| 02:00–08:00 | 32,771 | 0.00725 | 0.93190 | 31.8 | 11.3 | 12.3 | 16.4 |
| 02:00–09:00 | 36,511 | 0.00610 | 0.93475 | 28.7 | 20.2 | 10.3 | 11.4 |

## 2. Observation Geometry and Directional Effects

The preceding comparisons change the amount and composition of the observations. Their spatial arrangement also affects how candidate positions can be distinguished. Under M5, median errors across the five pools range from 3.73 to 18.35 km (Fig. 8(b)). The common distance quantile gives pool-specific $d_{50}^{\mathrm{gen}}$ values from 55.08 to 216.34 km. The comparison therefore reflects both observation geometry and the physical scale of source effects.

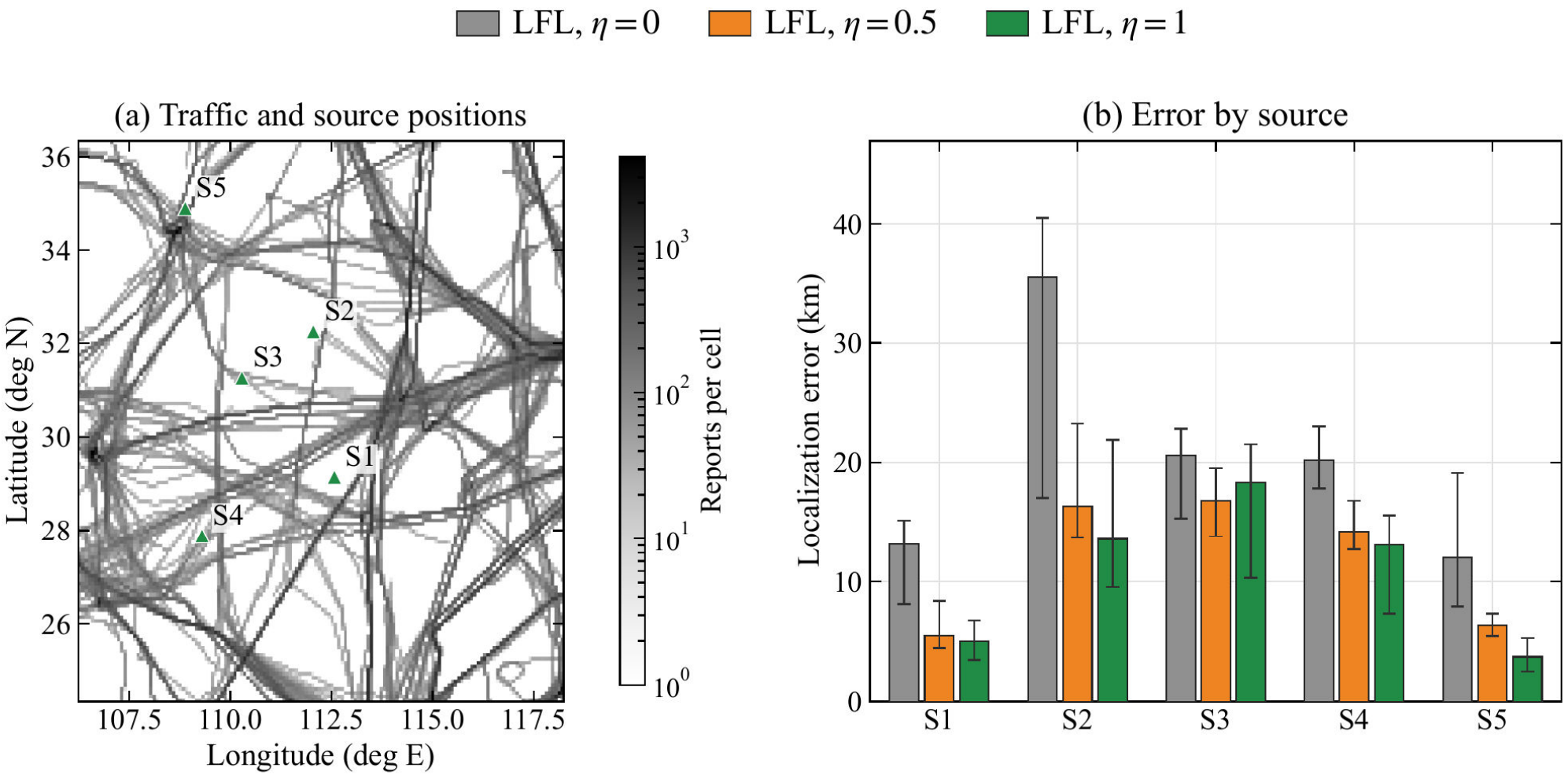

**Fig. 8** Observation distributions and LFL localization under M5: (a) measured observation density and simulated source positions; (b) median errors and IQRs over ten additional label realizations per source

With response parameters held fixed, candidate displacement changes predicted probabilities most strongly at observations near the radial transition. Observations in nonparallel directions provide complementary constraints on the two horizontal coordinates. Positional sensitivity thus depends jointly on observation distances and directions. Broad angular coverage is most informative when observations also sample the transition region.

The angular-sector experiment changes the directionality of source effects while retaining the observation pool. Using the reference configuration, the mask in (20) restricts source-induced effects to sectors of $90^\circ$, $180^\circ$, $270^\circ$, or $360^\circ$. Probability rescaling preserves the expected affected fraction $\rho_x$. The corresponding median errors are 158.32, 128.94, 81.81, and 22.00 km (Fig. 7(d)). For the $90^\circ$ and $180^\circ$ sectors, median errors are also higher at $\eta = 1$ than at $\eta = 0$.

In narrow sectors, a radial response centered at the source can assign high anomaly probabilities to normal observations outside the affected sector. A displaced response can reduce those probabilities and obtain a higher normal-class score. As described by (12), this advantage can outweigh weaker anomalous support as $\eta$ increases. This is consistent with the higher errors at $\eta = 1$ in the narrow-sector conditions: the directional label pattern conflicts with the assumed radial response.

### 3. Radial Shape and Spatial Response Mismatch

The sector results motivate a broader comparison of generating responses under the same reference configuration. First, the Weibull radial response is replaced by logistic and hard-boundary profiles. All three use the same slant-distance quantile, radio-horizon restriction, and expected affected fraction within each pool. Their definitions are given in Appendix B. The generating logistic response uses prescribed parameters and slant distance, whereas the localization response is calibrated from labels using horizontal distance.

The Weibull, logistic, and hard-boundary generators give median errors of 22.00, 13.59, and 9.74 km, respectively (Fig. 9(a)). With the expected affected count fixed, these differences relate to the radial distribution of source effects. Sharper transitions can strengthen positional constraints when observations sample them in several nonparallel directions.

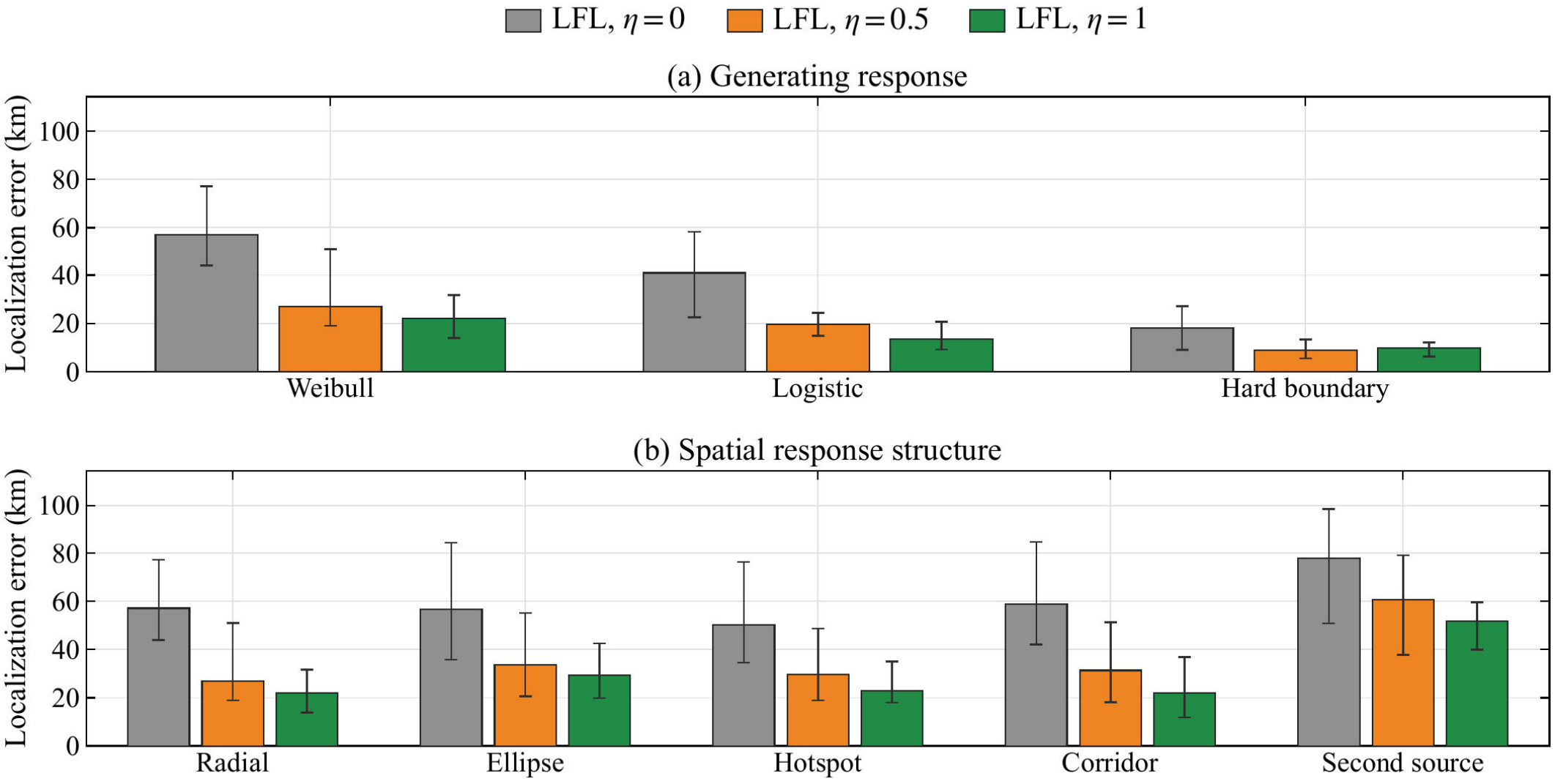

**Fig. 9** LFL sensitivity to (a) the generating radial response and (b) spatial response structure. Bars show medians, and error bars span the first to third quartiles over 50 trials per condition. The Weibull case in (a) and the radial reference in (b) use the same reference trials

The structural comparison introduces an elliptical response, an offset Gaussian hotspot, a traffic-aligned corridor, or a weaker secondary source. The primary source remains the localization target, and rescaling preserves the expected affected fraction. Appendix D defines these responses. Relative to the radial reference of $22.00$ km, the ellipse, hotspot, corridor, and secondary-source conditions give median errors of 29.34, 22.98, 22.08, and $51.72$ km, respectively (Fig. 9(b)).

The ellipse preserves the source center but changes transition distances with direction. Under uneven route sampling, a shifted radial center can better represent the sampled pattern. The hotspot and corridor retain a primary radial component, and their median errors remain close to the reference. The secondary source produces the largest increase in median error. Its separate center and visibility region introduce another anomaly concentration that can support a competing location.

Changes in radial decay redistribute source-related contrast with distance around a common center. Directional distortions and secondary sources change the balance of label evidence across directions or regions. Under nonuniform sampling, fitting these constraints with a single radial response can favor a center displaced from the primary source.

## E. Discussion and Applicability

Taken together, the experiments indicate that label contrast sampled near the radial transition across multiple directions effectively constrains a common source center. Class-mean scoring controls the direct impact of unequal class sizes, while event-specific calibration adapts the response to each event’s radial profile. Dense airways still carry greater influence within each class, so sampling geometry continues to shape the score. We also evaluated an altitude-aware variant of LFL that masks observations outside the smooth-Earth $(4/3)R_e$ radio horizon ($\gamma_i(\boldsymbol{s}) = 0$) to $p_0$ during calibration and scoring using reported altitude $h_i$ and $h_s = 50$ m; across both the real events and M1–M6, this variant yielded no consistent accuracy improvement over the purely horizontal formulation. For cruising aircraft, the smooth-Earth radio horizon generally lies beyond typical transition distances where the calibrated logistic curve already decays toward $p_0$, whereas terrain blockage, unknown emitter elevation, and altitude discrepancies limit the accuracy of an idealized horizon boundary at lower altitudes. Overall, the normal-class weight governs the trade-off between positive and negative evidence, and LFL is well suited to events dominated by a single, approximately stationary transmitter whose spatial effects are reasonably represented by a radial response.

## V. Conclusion

LFL was developed to localize GNSS interference transmitters using both normal and anomalous ADS-B observations. Event-calibrated radial responses and class-mean log scores convert these labels into a criterion for ranking candidate transmitter locations. Across the six combinations of two events and three label fields, the median geodesic distance to transmitter locations established after the events was 12.3 km for LFL and 17.4 km for LOS-only. In the controlled M1–M6 experiments, adding the normal-observation score reduced median error relative to its omission in every setting.

These findings support localization from the spatial contrast between normal and anomalous ADS-B labels, even when individual screening decisions are imperfect. Normal observations help distinguish candidate transmitter locations that receive similar support from anomalous observations. A candidate loses support when it predicts frequent anomalies at locations where normal observations are recorded. Future work will extend the response model to directional interference patterns and multiple transmitters.

## Appendix A

## Source and Observation-Pool Construction

Observation positions are projected onto a local equidistant plane. Provisional search centers are generated at 50-km intervals and at least 180 km from the data boundary. Five centers separated by at least 250 km are selected to span different observation densities and directional coverage. At each center, these properties are summarized by the observation count and normalized 36-sector azimuth entropy within 650 km. These statistics are calculated before the source offsets are applied. A simulated source is placed off-center within the search region associated with each selected center. The source coordinates are listed in Table 6.

For each simulated source, observations within a horizontal distance of 650 km are used to construct the observation pool. Approximately uniform temporal sampling is applied, with at most 400 observations per track and 250,000 observations per pool. The pool sizes are reported in Table 6. For each source, the observation pool and candidate grid remain fixed across generating conditions.

**Table 6**
Simulated source locations and fixed observation-pool sizes.

| Source | Latitude (°N) | Longitude (°E) | Pool size |
| --- | --- | --- | --- |
| S1 | 29.1456 | 112.5711 | 250,000 |
| S2 | 32.2483 | 112.0519 | 233,964 |
| S3 | 31.2591 | 110.2866 | 231,607 |
| S4 | 27.8866 | 109.3000 | 197,326 |
| S5 | 34.9013 | 108.8847 | 140,384 |

# Appendix B

# Common Generating Model

For a simulated source at $\boldsymbol{s}_0$, $r_i^{\mathrm{proj}}(\boldsymbol{s}_0)$ denotes the horizontal distance from the source to observation $i$ in the local projection plane. This distance is used to compute the slant distance and determine line-of-sight visibility:

$$
\begin{aligned}
d_i(\boldsymbol{s}_0) &= \sqrt{[r_i^{\mathrm{proj}}(\boldsymbol{s}_0)]^2 + (h_i - h_s)^2}, \\
d_h(h) &= \sqrt{2R_{\mathrm{e}}^{\mathrm{eff}}h + h^2}, \\
\gamma_i(\boldsymbol{s}_0) &= \mathbb{I}\left[r_i^{\mathrm{proj}}(\boldsymbol{s}_0) \le d_h(h_s) + d_h(h_i)\right].
\end{aligned}
\tag{17}
$$

Here, $h_i$ is aircraft altitude, $h_s = 50$ m is source height, and $R_{\mathrm{e}}^{\mathrm{eff}} = (4/3)R_{\mathrm{e}}$, where $R_{\mathrm{e}}$ is the Earth radius (International Telecommunication Union 2017). Distances and heights are expressed in consistent units. The indicator $\gamma_i$ equals 1 within the modeled radio horizon and 0 outside it. The fixed source argument is omitted below.

The reference Weibull profile allows the distance scale and decay shape to be varied separately:

$$
q_i^{\mathrm{Wei}} = \exp\left[-\ln 2 \left(\frac{d_i}{d_{50}^{\mathrm{gen}}}\right)^{\nu}\right]. \tag{18}
$$

The exponent $\nu$ controls the decay shape. The scale $d_{50}^{\mathrm{gen}}$ is the $q_{d_{50}}$ quantile of slant distances among observations with $\gamma_i = 1$. Table 7 lists the six Weibull generating configurations M1–M6 used in the multi-setting evaluations.

**Table 7**
Weibull generating settings M1–M6.

| Setting | $\rho_x$ | $q_{d_{50}}$ | $\nu$ |
| --- | --- | --- | --- |
| M1 | 0.005 | 0.10 | 1.5 |
| M2 | 0.005 | 0.10 | 3.0 |
| M3 | 0.005 | 0.20 | 3.0 |
| M4 | 0.010 | 0.10 | 1.5 |
| M5 | 0.010 | 0.10 | 3.0 |
| M6 | 0.010 | 0.20 | 3.0 |

For the radial-shape comparison, the Weibull profile is replaced by a logistic profile,

$$q_i = \left[1 + \exp\left(\frac{d_i - d_{50}^{\mathrm{gen}}}{w_{\mathrm{gen}}}\right)\right]^{-1}, \tag{19}$$

where $w_{\mathrm{gen}} = \max(0.15 d_{50}^{\mathrm{gen}}, 10\ \mathrm{km})$, or by a hard boundary with influence 1 for $d_i \leq d_{50}^{\mathrm{gen}}$ and 0 otherwise. Both alternatives use the same distance scale as the Weibull profile.

For each raw profile $q_i$, the horizon-masked influence is $\tilde{q}_i = \gamma_i q_i$. The probability that observation $i$ is affected is set to $p_{x,i} = \min\{c\tilde{q}_i,\ 0.8\}$. For each profile and observation pool, the common scale factor $c$ is determined by bisection so that the mean of these probabilities over the full pool equals the prescribed affected fraction $\rho_x$. The latent state is then sampled as $x_i \sim \mathrm{Bernoulli}(p_{x,i})$, and the screening label is generated from $x_i$ according to (14).

# Appendix C

# Angular Restriction

The reference radial influence is restricted to a sector with angular width $\Theta$ and center azimuth $\varphi_c$. The angular mask is

$$m_i(\Theta, \varphi_c) = \mathbb{I}\left[\left|\mathrm{wrap}_{180}(\varphi_i - \varphi_c)\right| \leq \Theta/2\right], \tag{20}$$

where $\varphi_i$ is the observation azimuth relative to the source. The operator $\mathrm{wrap}_{180}$ maps angle differences to $[-180^\circ, 180^\circ)$. The tested angular widths are $\Theta \in \{90^\circ, 180^\circ, 270^\circ, 360^\circ\}$.

The masked influence is $\tilde{q}_i = \gamma_i m_i q_i^{\mathrm{Wei}}$. It is converted to affected-state probabilities using the common scaling rule, preserving the pool-mean probability $\rho_x$. For each source and seed, the sector center remains fixed across angular widths. The complete observation pool is retained, so the mask changes the spatial extent of source effects without changing observation coverage.

# Appendix D

## Structural Mismatch Responses

The structural tests use $\nu = 1.5$ and $q_{d_{50}} = 0.35$. Each response is converted to affected-state probabilities using the common scaling rule. Screening probabilities, observation pools, and candidate grids remain fixed. Response orientations and auxiliary locations are determined for each source and seed. Let $\boldsymbol{r}_i$ denote the projected horizontal position of observation $i$. The primary-source radial reference is

$$\tilde{q}_i^{\mathrm{rad}} = \gamma_i(\boldsymbol{s}_0) q_i^{\mathrm{Wei}}(\boldsymbol{s}_0). \tag{21}$$

The elliptical response changes the spatial reach with direction. Let $(u_i, v_i)$ be rotated horizontal coordinates centered on the primary source. A horizontal axis ratio of 2 is obtained using

$$\begin{aligned}
d_i^{\mathrm{ani}} &= \sqrt{u_i^2/2 + 2v_i^2 + (h_i - h_s)^2}, \\
\tilde{q}_i^{\mathrm{ani}} &= \gamma_i(\boldsymbol{s}_0) \exp\left[-\ln 2 \left(\frac{d_i^{\mathrm{ani}}}{d_{50}^{\mathrm{gen}}}\right)^{\nu}\right].
\end{aligned} \tag{22}$$

The hotspot response adds an offset Gaussian component to the radial reference:

$$\begin{aligned}
\tilde{q}_i^{\mathrm{hot}} = {} & 0.75\tilde{q}_i^{\mathrm{rad}} \\
& + 0.25\gamma_i(\boldsymbol{s}_0) \exp\left[-\frac{\|\boldsymbol{r}_i - \boldsymbol{r}_h\|^2}{2\sigma_h^2}\right].
\end{aligned} \tag{23}$$

The Gaussian scale is $\sigma_h = 45$ km. The hotspot center $\boldsymbol{r}_h$ is placed 140 km from the primary source and at least 30 km inside the search-region boundary.

The corridor response adds a component aligned with a densely sampled route. To select its anchor, observations at least 100 km from the primary source and 20 km inside the search-region boundary are grouped into 25-km square cells. Cells containing at least 50 observations are ranked by occupancy. One cell is selected from the highest-occupancy 20%, and its observation centroid defines the anchor. The leading principal axis of observations within 120 km of the anchor defines the corridor direction. Let $r_{\parallel,i}$ and $r_{\perp,i}$ denote distances from the anchor along and across this direction:

$$\begin{aligned}
\tilde{q}_i^{\mathrm{route}} = {} & 0.75\tilde{q}_i^{\mathrm{rad}} \\
& + 0.25\gamma_i(\boldsymbol{s}_0) \exp\left[-\frac{r_{\perp,i}^2}{2\sigma_r^2}\right] \\
& \quad \times \mathbb{I}[|r_{\parallel,i}| \le L_r]\, \mathbb{I}[r_i^{\mathrm{proj}}(\boldsymbol{s}_0) \ge r_{\min}],
\end{aligned} \tag{24}$$

Here, $\sigma_r = 15$ km is the transverse Gaussian scale, $L_r = 180$ km is the corridor half-length, and $r_{\min} = 100$ km excludes the added component near the primary source.

The secondary-source response adds a second Weibull component:

$$\tilde{q}_i^{\text{sec}} = 0.70\tilde{q}_i^{\text{rad}} + 0.30\gamma_i(\boldsymbol{s}_1)q_i^{\text{Wei}}(\boldsymbol{s}_1). \tag{25}$$

The secondary source $\boldsymbol{s}_1$ is placed 160 km from the primary source and at least 30 km inside the search-region boundary. Both sources use the same height and Weibull parameters, with separate radio-horizon constraints.